\documentclass[twocolumn]{article}

\usepackage[square,numbers,sort&compress,comma]{natbib}
\usepackage{amsmath}
\usepackage{amssymb}
\usepackage{caption}
\usepackage{graphicx}
\usepackage{latexsym}
\usepackage{times}
\usepackage{booktabs}
\usepackage[hidelinks]{hyperref}
\usepackage{xcolor}

\topmargin - 12pt
\renewenvironment{abstract}%
              {%
               \small%
               {\bfseries \abstractname}%
               \par%
               \vspace{10pt}%
              }%

\renewcommand\abstractname{Abstract}

\newcommand{\nomenclature}%
              [1]%
              {%
               \bgroup%
               \flushleft%
               \small\bf%
               #1%
               \par%
               \egroup%
              }%

\renewcommand{\section}%
              [1]%
              {%
               \bgroup%
               \flushleft%
               \small\bf%
               \refstepcounter{section}%
               \thesection. #1%
               \par%
               \egroup%
              }%

\renewcommand{\subsection}%
              [1]%
              {%
               \bgroup%
               \flushleft%
               \small\em%
               \refstepcounter{subsection}%
               \thesection.%
               \arabic{subsection}. #1%
               \par%
               \egroup%
              }%

\renewcommand{\subsubsection}%
              [1]%
              {%
               \bgroup%
               \flushleft%
               \small\em%
               \refstepcounter{subsubsection}%
               \thesection.%
               \arabic{subsection}.%
               \arabic{subsubsection}. #1%
               \par%
               \egroup%
              }%

\newcommand{\acknowledgement}%
              [1]%
              {%
               \bgroup%
               \flushleft%
               \small\bf%
               #1%
               \par%
               \egroup%
              }%

\newcommand{\sectionbib}%
              [1]%
              {%
               \bgroup%
               \flushleft%
               \small\bf%
               #1%
               \par%
               \egroup%
              }%

\usepackage{mathtools}
\usepackage[final,tracking=true,kerning=true,spacing=true]{microtype}
\begin{document}
\frenchspacing
\small
\baselineskip 10pt
\setcounter{page}{1}

\title{\LARGE \bf
Zero-shot prediction of thermoacoustic instability precursors via phase-space reconstruction and CNN-based recurrence learning}

\author{{\large Rahul Agarwal$^{a}$, Mustafa A. Mohamad$^{a,*}$}\\[10pt]
        {\footnotesize \em $^{a}$Department of Mechanical and Manufacturing Engineering, University of Calgary, Calgary, T2N 1N4, AB, Canada}\\[-5pt]}

\date{}

\twocolumn[\begin{@twocolumnfalse}
\maketitle
\rule{\textwidth}{0.5pt}
\vspace{-5pt}

\begin{abstract}
Thermoacoustic instability poses a major challenge to the reliable operation of combustion systems, yet many existing prediction approaches rely on system-specific training data and therefore require retraining or calibration when applied to new  configurations. Here, we present two frameworks for instability prediction, both based on phase-space reconstruction of scalar pressure measurements, and evaluate them on two   distinct experimental setups: an annular combustor fueled with a hydrogen--methane blend exhibiting isolated instability episodes, and a small-scale   methane--air combustor exhibiting rapidly recurring instability events. A cluster-based anomaly detection framework serves as a   data-driven baseline by computing a probabilistic atlas of the system attractor directly from experimental data. A convolutional neural network trained   on synthetic data consisting of  766 labeled   recurrence matrices generated from a reduced-order model is evaluated zero-shot on both configurations. On the annular combustor, the deep learning approach achieves a mean warning time of 11.1~seconds, compared to 7.8~seconds for the cluster-based baseline  on the same  holdout set. On the small-scale combustor, the deep learning approach yields a mean warning time of 1.692~seconds, compared to 0.119~seconds for the baseline. The results indicate that recurrence structure encodes precursor patterns that remain informative across synthetic and experimental combustor dynamics, supporting  zero-shot instability prediction without combustor-specific retraining.
\end{abstract}
\vspace{10pt}

{\bf Novelty and significance statement}

\vspace{10pt}
This work addresses the challenge of generalization in thermoacoustic instability precursor prediction. A convolutional neural network trained exclusively on synthetic data from a reduced-order model is evaluated zero-shot on two experimentally distinct combustor systems, thereby avoiding the threshold-dependent calibration required by many recurrence-based quantification approaches~\cite{nair2014b,nair2015}. The approach also avoids the need for combustor-specific training data used by many existing deep learning methods~\cite{zhou2021,lyu2021,cellier2021}. A cluster-based anomaly detection approach based on the same phase-space reconstruction and calibrated using target combustor data is used as a baseline. Evaluation across two configurations differing in geometry, fuel composition, and instability behavior provides a stringent assessment demonstrating cross-configuration transferability.

\vspace{5pt}
\parbox{1.0\textwidth}{\footnotesize {\em Keywords:} Thermoacoustic instability; precursor prediction; recurrence analysis; deep learning; transfer learning}
\rule{\textwidth}{0.5pt}
{\footnotesize *Corresponding author.\hfill Published in \emph{Proc. Combust. Inst.} 42 (2026) 106063. \href{https://doi.org/10.1016/j.proci.2026.106063}{doi:10.1016/j.proci.2026.106063}}
\vspace{5pt}
\end{@twocolumnfalse}]

\section{Introduction\label{sec:introduction}} \addvspace{10pt}

Thermoacoustic instabilities (TAI) arise from the coupling between unsteady heat release and acoustic pressure oscillations, leading to high-amplitude fluctuations that restrict operating envelopes and threaten structural integrity in gas turbines and rocket engines. Modern lean-premixed combustion strategies,  developed to reduce NO\textsubscript{x} emissions,  exhibit increased susceptibility to TAI. This motivates the need for active control systems capable of providing early warning of instability onset with sufficient lead time for actuator response. However, a generalizable framework for TAI onset prediction remains unavailable.

Research on TAI precursor detection has evolved through three main approaches: statistical methods, nonlinear dynamics-based analyses, and machine learning techniques. Statistical methods pioneered by Lieuwen~\cite{lieuwen2005} quantified the proximity to instability through the autocorrelation decay of combustion noise, extracting effective damping coefficients as early warning indicators. Nonlinear dynamics analyses have  shown that TAI is accompanied by a gradual loss of chaos and transitions through intermittent states. Nair et al.~\cite{nair2013}  reported that TAI exhibits high-dimensional chaos, with multifractal behavior observed in combustion noise~\cite{nair2014a}, and subsequently proposed that intermittency precedes TAI. Recurrence quantification analysis (RQA) was then introduced to detect this precursor stage. Subsequent studies extended these ideas: Kasthuri et al.~\cite{kasthuri2019} applied RQA and multifractal theory to characterize transitions in liquid rocket combustors, while Godavarthi et al.~\cite{godavarthi2017} employed recurrence networks for dynamical transition analysis. However, RQA-based indicators require threshold calibration for each system, operating condition, and geometry, which limits generalizability.

Machine learning approaches have recently gained traction for TAI prediction. Traditional methods employing support vector machines~\cite{hachijo2019,kobayashi2019} combine RQA-derived features with classifiers to detect instability onset, but these hand-engineered features are system-specific and require threshold tuning. Deep learning methods have shown greater promise: Zhou et al.~\cite{zhou2021} demonstrated high prediction accuracy using convolutional neural networks (CNNs) on flame imagery, while Lyu et al.~\cite{lyu2021} developed frameworks for categorizing combustion dynamical states and identifying TAI precursors. More recently, Cellier et al.~\cite{cellier2021} employed convolutional recurrent neural networks for precursor detection in swirled combustors. Despite these advances,  most existing approaches  rely on extensive training data from the specific   combustor under investigation, and their ability to generalize across geometries, fuels, or operating conditions remains limited.

The primary obstacle to generalization arises from the strongly configuration-dependent nature of combustion dynamics. Heat-release response functions, acoustic mode structures, and thermoacoustic coupling mechanisms vary substantially with combustor geometry, fuel composition, injection strategy, and boundary conditions. As a result, models trained on one combustor configuration rarely generalize reliably when applied to a different configuration, requiring repeated data collection and model retraining.

In this work, two frameworks for thermoacoustic-instability precursor detection are considered, both based on phase-space reconstruction of scalar pressure measurements. A cluster-based anomaly detection method constructs a probabilistic atlas of the reconstructed attractor from experimental data and identifies precursors as excursions into rarely visited phase-space regions, providing a baseline when experimental training data are available. The deep learning framework trains a convolutional neural network on synthetic data from a reduced-order model~\cite{matveev2003} and deploys it on experimental measurements without retraining, exploiting signatures in the recurrence matrices that encode the dynamical state independently of the underlying physical mechanism  that generates the signal~\cite{marwan2002,klimaszewska2009}. Both methods are evaluated on two distinct combustor systems: an annular combustor fueled with a hydrogen--methane blend~\cite{indlekofer2021} and a small-scale combustor fueled with methane--air~\cite{heydarlaki2019}. The remainder of the paper is organized as follows: Section~\ref{sec:section_2} describes the methods, Section~\ref{sec:experiment} describes the experimental datasets, Section~\ref{sec:results} presents the results and comparative assessment, and Section~\ref{sec:conclusions} presents the conclusions.

\section{Methodology\label{sec:section_2}} \addvspace{10pt}

\begin{figure*}[ht!]
    \centering
    \includegraphics[width=\textwidth]{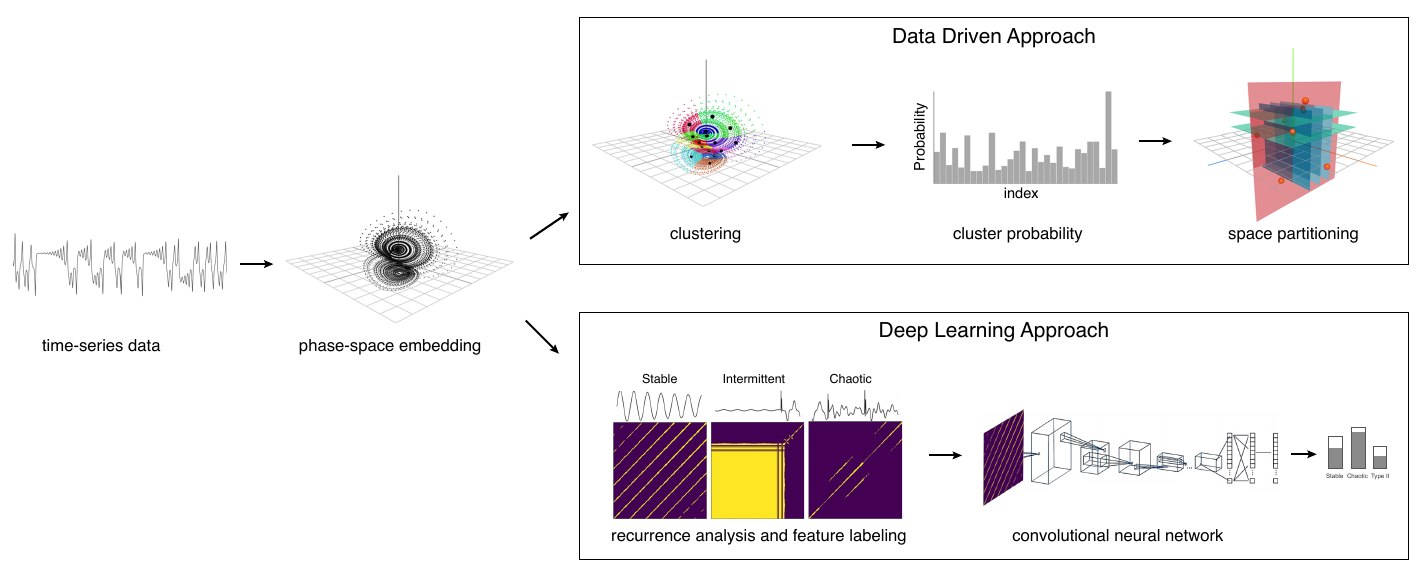}\addvspace{5pt}
    \caption{\footnotesize Schematic overview of the two prediction frameworks. Both approaches begin by embedding the pressure time series into a reconstructed phase-space attractor. The data-driven approach (top) partitions the attractor using k-means clustering and uses the resulting cluster probabilities to identify rare phase-space states. The deep learning approach (bottom) constructs recurrence matrices that encode stable, intermittent, and chaotic regimes, which are then classified by a convolutional neural network to detect instability precursors.
}
    \label{fig:methodology_overview}
\end{figure*}

Two complementary approaches are considered for thermoacoustic instability precursor prediction, both based on phase-space reconstruction of scalar pressure measurements. Fig.~\ref{fig:methodology_overview} provides a schematic overview of both pipelines. The phase-space reconstruction procedure is  introduced first, followed by descriptions of the two prediction frameworks.

\subsection{Phase-space reconstruction}
The combustor's dynamical  state is inferred from a single scalar pressure measurement $x(t)$. By Takens' embedding theorem~\cite{takens1981}, the  underlying  system dynamics may be reconstructed from delay-coordinate vectors of the form
\begin{multline}
\mathbf{p}_i(d) = [x(t_i), x(t_i + \tau), x(t_i + 2\tau), \ldots,\\  x(t_i + (d-1)\tau)]
\end{multline}
where $\tau$ is the time delay and $d$ is the embedding dimension.

The optimal time delay $\tau_\text{opt}$ is selected as the first local minimum of the average mutual information~\cite{abarbanel1993},
\begin{multline}
I(x(t), x(t+\tau)) = \sum_{ij} P_{ij}(x(t), x(t + \tau))
\\ \times
\log \biggl(
\frac{P_{ij}(x(t), x(t + \tau))}
{P_i(x(t))P_j(x(t + \tau))}
\biggr),
\end{multline}
where $P_i$ is the marginal probability that $x(t)$ falls in bin $i$, and $P_{ij}$ is the corresponding joint probability for the delayed pair $(x(t),x(t+\tau))$.

The minimum embedding dimension $d$ is estimated using a modified version of Cao's method~\cite{cao1997}. For each point $\mathbf{p}_i$ in phase space, the $k=5$ nearest neighbors $\mathcal{N}_k(i,d)$ are identified at each embedding dimension $d$, and
\begin{equation}
a_k(i, d) = \max_{j \in \mathcal{N}_k(i,d)} \lVert\mathbf{p}_i(d) - \mathbf{p}_j(d)\rVert,
\end{equation}
where $\lVert\cdot\rVert$ denotes the Euclidean distance. Averaging over all   embedded state vectors   gives
\begin{equation}
E(d) = \frac{1}{N - d\tau_\text{opt}} \sum_{i=1}^{N-d\tau_\text{opt}} a_k(i, d),
\end{equation}
where $N$ is the total number of samples in the time series, and the saturation criterion is assessed through
\begin{multline}
E_1(d) = \frac{1}{N - (d+1)\tau_\text{opt}} \\\times\sum_{i=1}^{N-(d+1)\tau_\text{opt}} \frac{a_k(i, d+1)}{a_k(i, d)},
\end{multline}
where  $d_0$ denotes the smallest embedding dimension at which $E_1(d)$ saturates,
so that $d_0 + 1$ gives the minimum embedding dimension.
To distinguish deterministic from stochastic signals, we compute
\begin{align}
E_2(d) &= \frac{E^*(d+1)}{E^*(d)},
\\
E^*(d) &= \begin{aligned}[t]
\frac{1}{N - d\tau_{\mathrm{opt}}}
\sum_{i=1}^{N-d\tau_{\mathrm{opt}}}
\Bigl|
x(t_i + d\tau_{\mathrm{opt}})
\\
\qquad
- x(t_{n(i,d)} + d\tau_{\mathrm{opt}})
\Bigr|,
\end{aligned}
\end{align}
where $n(i,d)$ denotes the index of the nearest neighbor of point $\mathbf{p}_i$ in the $d$-dimensional reconstructed phase space; for deterministic signals $E_2(d) \neq 1$ for some $d$,   whereas for stochastic signals  $E_2(d)\approx 1$ for all $d$~\cite{cao1997}.

The AMI criterion on the training pressure signal for Experiment~1 gave an optimal lag of $\tau_{\mathrm{opt}} = 40$ samples at a sampling rate of 51.2~kHz. A value of $\tau = 50$ samples was adopted because it is consistent with this estimate and corresponds to a physical time lag of 0.98~ms, in close agreement with the embedding delay of 1~ms employed by Nair and Sujith~\cite{nair2015} for phase-space reconstruction of thermoacoustic pressure signals. The same value of $\tau = 50$ samples was applied to Experiment~2 to maintain methodological consistency, where it corresponds to a physical time lag of 5~ms at the 10~kHz sampling rate of that dataset. The embedding dimension was determined to be $d = 3$, which adequately resolves the reconstructed attractor geometry.  The embedded vectors are subsequently   $z$-score normalized, with normalization parameters estimated from the training data.

\subsection{Cluster-based framework\label{sec:section_2.1}} \addvspace{10pt}

Thermoacoustic instability manifests as a qualitative change in the system's dynamical state: the pressure signal transitions from low-amplitude broadband fluctuations to high-amplitude, coherent oscillations. This transition is reflected in the geometry of the reconstructed phase-space attractor, where the system trajectory visits regions that are statistically rare under stable operating conditions. The cluster-based approach exploits this geometric transition by learning a probabilistic atlas of the attractor from training data and identifying excursions into low-probability phase-space regions as precursors to instability.

\textit{Probabilistic atlas of the attractor.}
The partitioning strategy is inspired by the cluster-based network modeling (CNM) framework of Fernex et al.~\cite{fernex2021}.  The reconstructed phase space is partitioned into $K = 30$ clusters using the $k$-means++ algorithm, applied to a uniformly subsampled subset of the training vectors.   The value for  $K$ was selected based on a sensitivity analysis.
The $k$-means++ initialization selects successive centroids with probability proportional to the squared distance from the nearest previously selected centroid. This promotes  a well-separated set of initial centroids and     increases   the likelihood that sparsely populated regions of phase space are represented during initialization. This initialization strategy is also used in~\cite{fernex2021}.

The resulting centroids $\{\mathbf{c}_k\}_{k=1}^{K}$ define a discrete atlas of the reconstructed attractor, and the empirical stationary probability of each cluster is estimated as
\begin{equation}
P_k = \frac{N_k}{\displaystyle\sum_{j=1}^{K} N_j},
\end{equation}
where $N_k$ is the number of training vectors assigned to cluster $k$. A KD-tree is constructed from the centroid positions to enable efficient nearest-neighbor lookup during evaluation.

\textit{Anomaly scoring and instability detection.}
During evaluation, each test observation $\mathbf{p}(t)$ is assigned to its nearest centroid. The rarity associated with cluster $k$ is defined as
\begin{equation}
r_k = 1 - P_k,
\end{equation}
and an instability precursor is declared when
\begin{equation}
r_{k(t)} > \theta,
\end{equation}
 where $\theta = 0.99$ for Experiment~1 and $\theta = 0.98$ for Experiment~2. For Experiment~1, $\theta = 0.99$ ensures that only states visited in fewer than 1\% of training observations are flagged as precursors, minimizing false alarms given the clear separation between commonly and rarely visited attractor states. For Experiment~2, the attractor rarity values span a narrower range across clusters, and $\theta = 0.98$ was selected to maintain adequate detection sensitivity.

\subsection{Deep learning framework\label{sec:section_2.2}} \addvspace{10pt}

The deep learning framework combines recurrence analysis with a convolutional neural network (CNN) to detect dynamical precursors to thermoacoustic instability. The reconstructed phase-space trajectories are first transformed into recurrence matrices, which are subsequently classified using a CNN, following the framework introduced in~\cite{agarwal2025}.

\textit{Signal preprocessing.} The raw pressure signals are preprocessed to extract the slow-time amplitude envelope associated with thermoacoustic instability growth. For Experiment~1, a short-time root-mean-square (RMS) envelope is computed using a sliding window of duration 50~ms with a hop size of 5~ms. The resulting  envelope is subsequently smoothed using a Savitzky-Golay filter (window length 1.0~s, polynomial order 3) and resampled onto a uniform 10{,}000-point grid via linear interpolation to ensure consistent temporal resolution across signals of varying duration.

For Experiment~2, the raw voltage signal is cleaned of outliers and converted to pressure fluctuations in kPa. A zero-phase FFT-based rectangular bandpass filter (120--170~Hz) is applied to isolate the frequency band associated with the envelope modulation. The amplitude envelope is then extracted from the analytic signal using the Hilbert transform, smoothed with a moving-average filter, and   decimated to 100~Hz.

In both cases, the processed envelopes are partitioned into overlapping segments of 200 points with a step size of 20 points (90\% overlap) prior to phase-space embedding.

\textit{Reduced-order model for synthetic training data.}
The CNN is trained exclusively on synthetic data generated from a deterministic reduced-order model of combustion instability adapted from Matveev and Culick~\cite{matveev2003}, which captures the essential dynamics of coupled oscillatory modes and threshold-triggered impulsive events. The model governs the evolution of modal amplitudes $\eta_n(t)$ through
\begin{equation}
\frac{d^2\eta_n}{dt^2} + 2\xi_n\omega_n\frac{d\eta_n}{dt} + \omega_n^2\eta_n = f_n(t),
\end{equation}
where $\omega_n$ is the natural frequency of the $n$-th mode, $\xi_n$ is the damping coefficient, and $f_n(t)$ is an impulsive forcing term consisting of instantaneous kicks triggered when a system variable exceeds a critical threshold,
\begin{equation}
f_n(t) = c\sum_j A_j\psi_n(x_j)\delta(t - t_j),
\end{equation}
with jump conditions
\begin{align}
\eta_n(t_j^+) - \eta_n(t_j^-) &= cA_j\psi_n(x_j), \\
\dot{\eta}_n(t_j^+) - \dot{\eta}_n(t_j^-) &= 0.
\end{align}
This closed-loop threshold-kick mechanism, depending on parameter values,  generates stable, intermittent, and chaotic regimes without stochastic forcing, with type~II intermittency serving as the precursor signature targeted by the classifier.  The model parameters were adapted from Nair and Sujith~\cite{nair2015}, who demonstrated that the resulting dynamics reproduce the qualitative progression through periodic, intermittent, and chaotic thermoacoustic regimes observed experimentally.

 Synthetic training data were generated from parameter sweeps
of the reduced-order model across multiple dynamical regimes. Representative synthetic pressure signals at $U_0 = 7$~m/s and their corresponding  recurrence matrices are shown in  the supplementary material, which also provides  additional dataset generation and labeling details.

\textit{Recurrence analysis and feature labeling.}
Given the reconstructed attractor, a recurrence matrix is computed as
\begin{equation}
R_{ij} = \Theta\bigl(\varepsilon - \lVert \mathbf{p}_i - \mathbf{p}_j \rVert\bigr),
\end{equation}
where $\Theta$ is the Heaviside function and $\varepsilon = 10\%$ of the maximum pairwise distance in the embedded attractor~\cite{klimaszewska2009} is  a proximity threshold. Periodic dynamics produce regularly spaced diagonal lines, chaotic dynamics yield irregular scatter, and intermittent dynamics are characterized by rectangular block structures corresponding to laminar phases~\cite{marwan2002,marwan2005}. Each recurrence matrix is labeled using two complementary diagnostics. The 0--1 test~\cite{gottwald2004} provides binary classification of regular versus chaotic dynamics via translation variables
\begin{equation}
\begin{split}
p(n) &= \sum_{j=1}^{n}(X_j - \bar{X})\cos(jc),\\
q(n) &= \sum_{j=1}^{n}(X_j - \bar{X})\sin(jc),
\end{split}
\end{equation}
mean square displacement
\begin{multline}
D(n) = \frac{1}{N-n}\sum_{j=1}^{N-n}
\bigl(p(j+n)-p(j)\bigr)^2 \\+  \bigl(q(j+n)-q(j)\bigr)^2,
\end{multline}
and diagnostic statistic
\begin{equation}
K = \operatorname{median}_c\Biggl(\frac{\operatorname{cov}(n,\,D(n))}{\sqrt{\operatorname{var}(n)\operatorname{var}(D(n))}}\Biggr),
\end{equation}
 where $K$ is computed from the mean square displacement $D(n)$, $n$ is the discrete lag index, and $\operatorname{cov}(\cdot,\cdot)$ and $\operatorname{var}(\cdot)$ denote the sample covariance and variance evaluated over $n$; $K$  converges to 0 for regular and 1 for chaotic dynamics.

Intermittency classification follows Klimaszewska and \.{Z}ebrowski~\cite{klimaszewska2009}, using connected-component structure in the binary recurrence matrix to identify the rectangular block patterns associated with laminar intermittent phases. Segments satisfying the intermittency criterion are assigned label~1. Otherwise, the 0--1 test is applied: $K \leq 0.2$ yields label~0 (periodic), whereas $K \geq 0.8$ yields label~2 (chaotic). Segments with $0.2 < K < 0.8$ are discarded as dynamically ambiguous.  Additional intermittency classification details are provided in the supplementary material.

The framework   targets type~II intermittency~\cite{pomeau1980}, in which the system hovers near a stable oscillatory state before destabilization,  a dynamical signature consistently observed during the precursor stage of thermoacoustic instability~\cite{nair2014b}.

\textit{CNN classification.}
A CNN trained on labeled recurrence matrices classifies dynamical states as stable, chaotic, or type~II intermittent~\cite{marwan2002,klimaszewska2009}. The network comprises three convolutional blocks with 32, 64, and 128 filters, each using $3\times3$ kernels, batch normalization, ReLU activation, and max-pooling. Early layers detect diagonal line structures characteristic of periodic dynamics, whereas deeper layers capture the block patterns associated with intermittency. A fully connected head of 128 units with dropout regularization ($p = 0.5$) feeds into the final classification layer, with class probabilities obtained by softmax.  Additional details on training and inference are provided in the supplementary material.
The network is trained entirely on synthetic data and evaluated directly on experimental pressure measurements.

\begin{figure*}[ht!]
    \centering
    \includegraphics[width=0.85\textwidth]{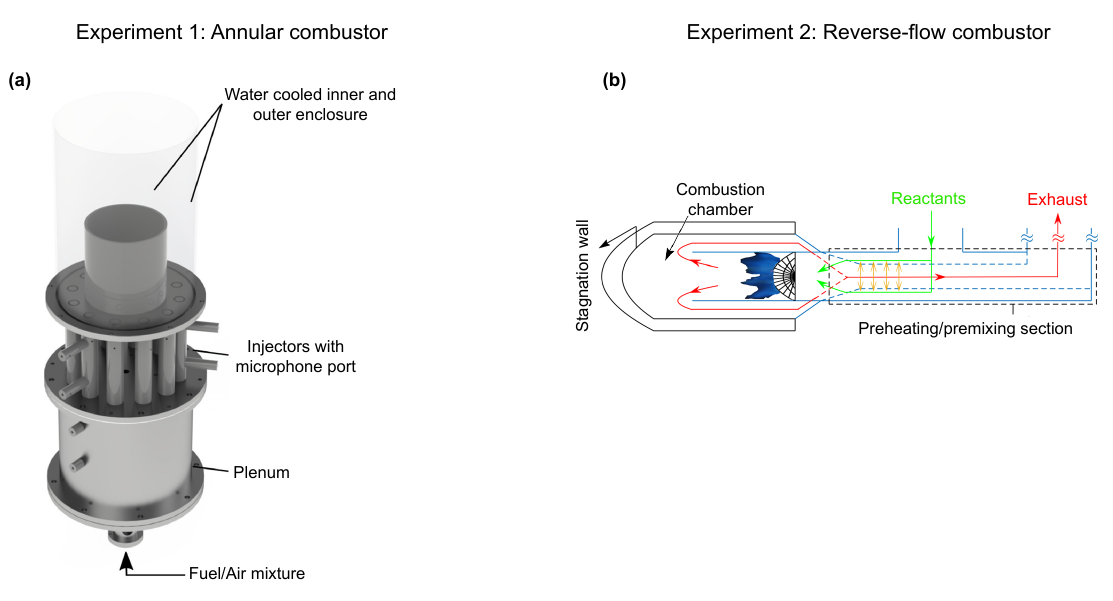}
    \caption{\footnotesize Experimental configurations. (a) Three-dimensional render of the annular combustor (Experiment~1), showing the water-cooled enclosure, injectors with microphone ports, plenum, and fuel/air mixture inlet. Adapted from Indlekofer et al.~\cite{indlekofer2021}. (b) Cross-sectional schematic of the reverse-flow combustor (Experiment~2), showing the combustion chamber, stagnation wall, preheating/premixing section, and the counter-current flow arrangement of reactants and products. Reproduced with permission from Heydarlaki et al.~\cite{heydarlaki2019}}
    \label{fig:experimental_apparatus}
\end{figure*}

\section{Experimental configuration\label{sec:experiment}} \addvspace{10pt}

Two experimental datasets are used to evaluate the proposed frameworks. The configurations   differ substantially in combustor geometry, fuel composition, and instability character, providing a useful test of cross-configuration transferability. The experimental setups are shown in Fig.~\ref{fig:experimental_apparatus}.

\subsection{Experiment 1: Annular combustor\label{sec:exp1}} \addvspace{10pt}

The first dataset is from the  annular combustor experiments by Indlekofer et al.~\cite{indlekofer2021}. The configuration consists of a premixed annular combustor with 12 equally spaced burners supplied by a common plenum. The combustor operates with a perfectly premixed mixture of 87.6\% hydrogen and 12.4\% methane by volume. The reader is referred to~\cite{indlekofer2021} for full experimental details.

The dataset consists of five pressure signals sampled at 51.2~kHz, each containing a single thermoacoustic instability episode. For the cluster-based approach, Signal~1 constitutes the training data; Signals~2--5 serve as the test set. The deep learning approach does not require   experimental training data; all five signals are available for evaluation.

\subsection{Experiment 2: Reverse-flow combustor\label{sec:exp2}} \addvspace{10pt}

The second dataset used for evaluation is from the small-scale reverse-flow combustor experiments of Heydarlaki et al.~\cite{heydarlaki2019}. In this configuration, hot combustion products flow through an inner tube while a premixed methane--air mixture flows in the opposite direction through the outer tube. Further details of the experimental setup can be found in Ref.~\cite{heydarlaki2019}.

The pressure signal analyzed here corresponds to Condition~A$^*$ in Table~1 of~\cite{heydarlaki2019}, with fuel-air equivalence ratio $\phi=0.75$.
The dataset consists of a single continuous pressure signal sampled at 10~kHz, containing multiple recurring thermoacoustic instability episodes. For the cluster-based approach, the first 70\% of the signal constitutes the training window and the remaining 30\% serves as the test set. The full signal is available for deep learning evaluation.

\begin{figure*}[ht!]
    \centering
    \includegraphics[width=0.9\textwidth]{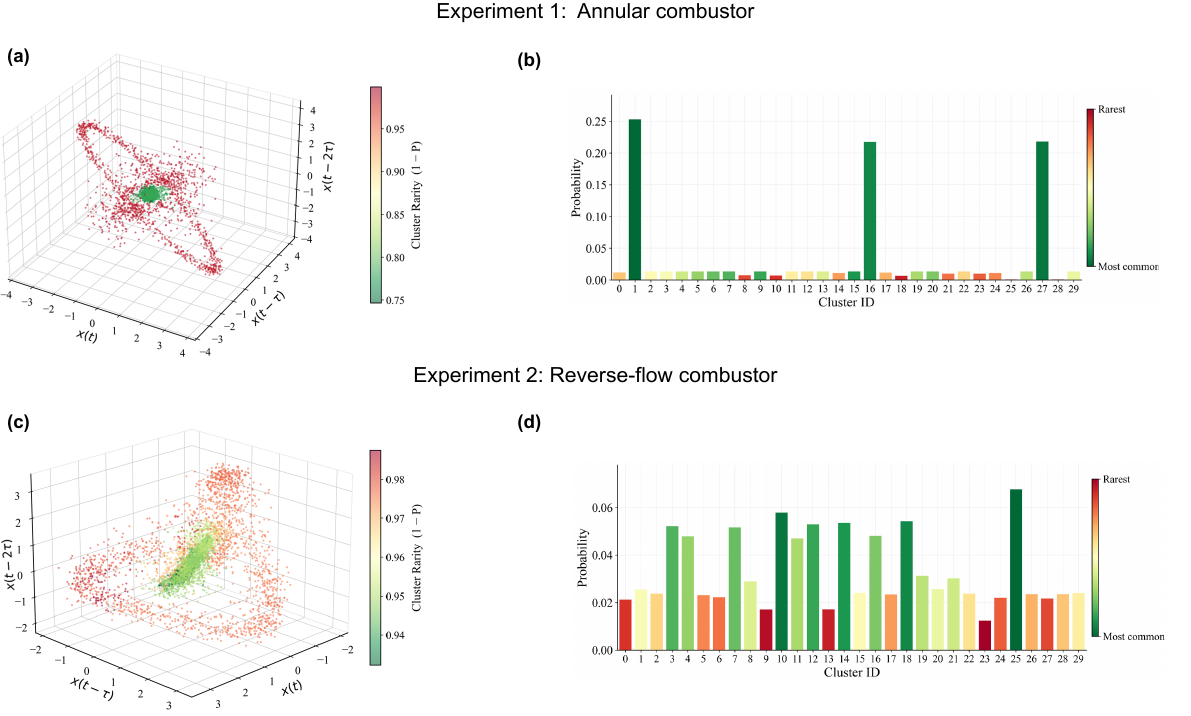}
\caption{\footnotesize
Cluster-based probabilistic atlas of the reconstructed attractor for the two experimental configurations.
(a,b) Experiment~1: annular combustor.
(c,d) Experiment~2: reverse-flow combustor.
(a,c) Three-dimensional phase-space   obtained from delay embedding of the pressure signal, with points colored by cluster rarity $r_k = 1 - P_k$.
(b,d) Empirical cluster occupancy probabilities $P_k$ for the $K = 30$ clusters, with bars colored from green (most frequent states) to red (rarest states).
}
    \label{fig:cluster_atlas}
\end{figure*}

\section{Results and discussion\label{sec:results}} \addvspace{10pt}

The warning time for each detected instability episode is defined as
\begin{equation}
\Delta t = t_{\text{peak}} - t_{\text{precursor}},
\end{equation}
where $t_{\text{peak}}$ is the time of maximum pressure amplitude and $t_{\text{precursor}}$ is the time of the first precursor flag. Because $t_{\text{peak}}$ is identified retrospectively, $\Delta t$ represents an upper bound on the practically available warning time.

\subsection{Probabilistic atlas of the reconstructed attractors\label{sec:results_atlas}} \addvspace{10pt}

Fig.~\ref{fig:cluster_atlas} shows the reconstructed attractors and cluster probability distributions for both configurations. For Experiment~1, the attractor exhibits a   toroidal geometry: three clusters (IDs~1, 16, and~27) collectively account for approximately 69\% of the training observations, with rarity values spanning 0.75--0.95. The resulting occupancy distribution provides clear separation between frequently and rarely visited dynamical states.

For Experiment~2, the attractor is more diffuse and the cluster probabilities are considerably more uniform: no single cluster dominates, the most probable cluster accounts for approximately 6.7\% of the observations, and rarity values lie within the narrower range 0.94--0.98. This near-uniform distribution reduces the discriminating power of the rarity-based detection scheme: when no clusters are clearly dominant, rare states cannot be well separated from typical states.

\subsection{Experiment 1: Annular combustor\label{sec:results_exp1}} \addvspace{10pt}

\begin{figure*}[ht!]
    \centering
    \includegraphics[width=\textwidth]{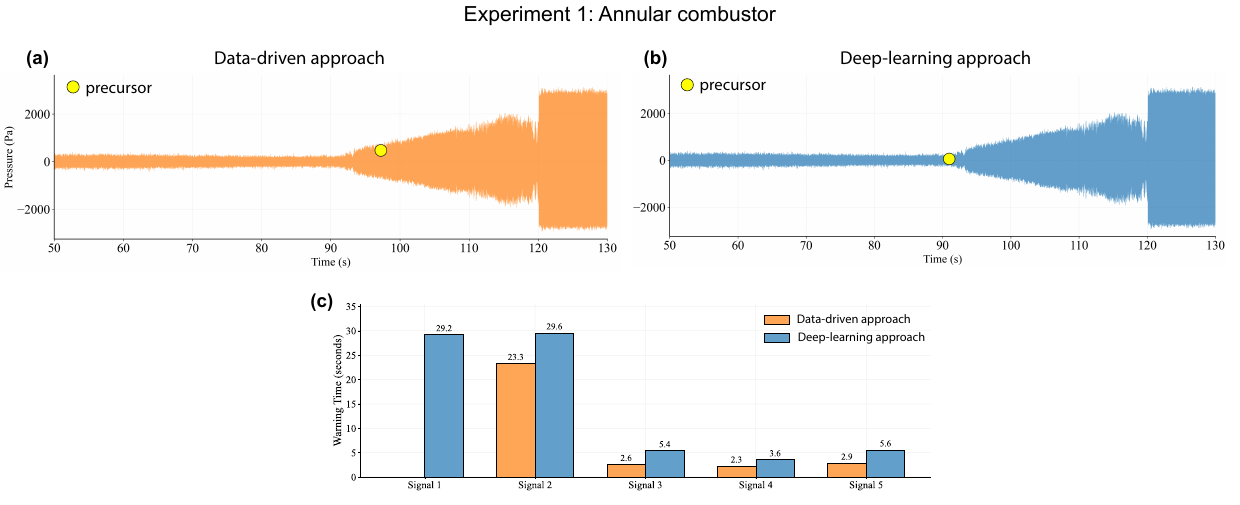}
\caption{\footnotesize Prediction results for Experiment~1 (annular combustor). (a) Representative pressure signal (Signal~2) with precursor detection for the cluster-based (data-driven) method. (b) Same signal analyzed by the deep learning method. (c) Warning times for all evaluated signals. Blue bars indicate the deep learning method (all five signals), while orange bars correspond to the cluster-based method (Signals~2--5 only; Signal~1 used for training).}
\label{fig:results_annular}
\end{figure*}

Fig.~\ref{fig:results_annular} shows the prediction results for the annular combustor. The representative pressure signal (Signal~2) illustrates precursor detection by both methods: the cluster-based method issues a flag at approximately 97~s, while the deep learning method issues its flag at approximately 91~s, providing an additional 6~seconds of lead time for this signal.

The cluster-based method is evaluated on Signals~2--5, as Signal~1 was used for training. Precursor warnings are issued for all four test signals, with warning times of 23.3, 2.6, 2.3, and 2.9~seconds for Signals~2--5, respectively, yielding a mean of 7.8~seconds. The deep learning method is evaluated on all five signals, with warning times of 29.2, 29.6, 5.4, 3.6, and 5.6~seconds for Signals~1--5, respectively, yielding a mean of 14.7~seconds.

 Evaluating both methods on the common holdout set of Signals~2--5 yields a mean warning time of 11.1~s for the deep learning method compared to 7.8~s for the cluster-based method, corresponding to a mean paired improvement of 3.3~s across the shared signals. Signal~1 is excluded from the cluster-based evaluation because it was used for training, whereas the deep learning framework evaluates all five signals, since additional training data are not required. The  mean warning time of 14.7~s reflects this full zero-shot evaluation setting.

 The variability in warning times across signals is primarily due to differences in the duration of the amplitude-growth phase preceding instability onset, since the signals were recorded under different ramp conditions that produce different transition times~\cite{indlekofer2021}. Signals~1--2 exhibit gradual amplitude growth over approximately 28--34~s, whereas Signals~3--5 transition more abruptly over approximately 3--9~s. Since precursor warnings are bounded by the duration of the growth phase, longer warning times are expected for the more gradual transitions.

The cluster-based baseline performs well on Signals~2--5, confirming that the reconstructed phase-space geometry contains precursor-relevant information that generalizes across different ramp conditions. The deep learning method provides longer warning times on all signals for which both methods can be compared.

Time-resolved prediction traces for Experiment~1 are shown in Fig.~\ref{fig:classification_traces}(a,b). The cluster-based rarity score rises above the detection threshold during the growth phase preceding instability onset, while the CNN produces a single localized intermittent classification during the early amplitude-growth phase, without spurious detections elsewhere in the signal.

\begin{figure*}[ht!]
    \centering
    \includegraphics[width=\textwidth]{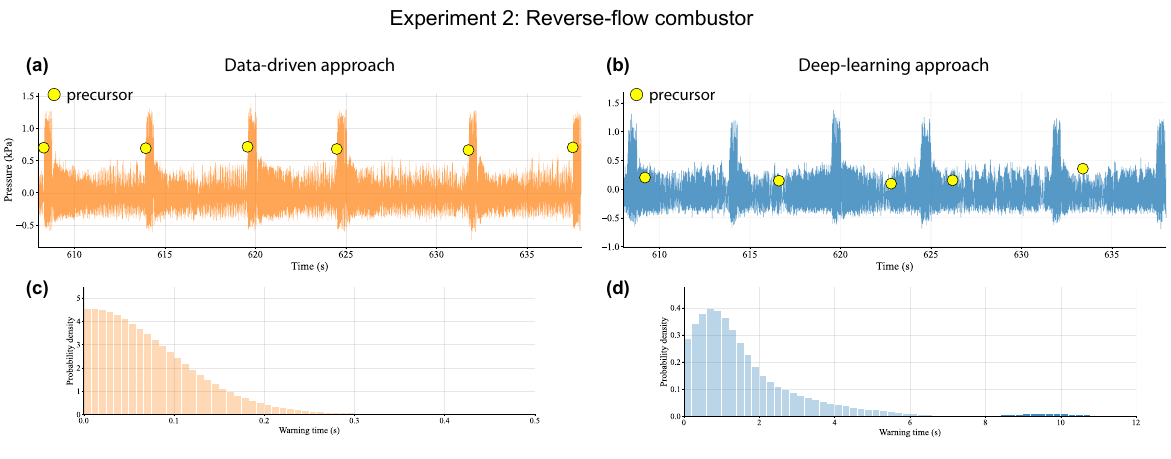}
    \caption{\footnotesize Prediction results for Experiment~2 (reverse-flow combustor). (a) Pressure signal showing precursor detection for the cluster-based method over the 30\% test window. (b) Amplitude envelope of the same signal analyzed by the deep learning method over the full signal. (c) Warning time distribution for the cluster-based method.
(d) Warning time distribution for the deep learning method.}
    \label{fig:results_sina}
\end{figure*}

\subsection{Experiment 2: Reverse-flow combustor\label{sec:results_exp2}} \addvspace{10pt}

The signal in Experiment 2 contains  recurring instability episodes, so  warning times are   summarized as a distribution.
Fig.~\ref{fig:results_sina} shows the prediction results for the reverse-flow combustor.

The cluster-based method, evaluated on the 30\% test window, produces a warning-time distribution   concentrated near zero  (median: 0.042~s; mean: 0.119~s), indicating detection at or immediately before instability onset with limited practical lead time. By contrast, the deep learning method, evaluated on the full signal, shows a right-skewed distribution with longer warning times (median: 1.300~s; mean: 1.692~s).

The near-zero warning times of the cluster-based method are primarily associated with the diffuse reconstructed attractor geometry in this configuration. Because instability episodes recur frequently, the system does not exhibit long intervals of clearly separated stable-regime dynamics between events. Consequently, the probabilistic atlas learned from the training data contains a broad range of inter-episode and transition states, making rare precursor states difficult to distinguish from typical stable states.  The cluster-based method evaluates each state vector independently and does not depend on the history of previous instability events; thus, the recurring nature of the signal affects detection indirectly by reducing the separation between common and rare regions of the reconstructed attractor. This is reflected in the narrow range of cluster rarity values, 0.94–0.98, which reduces the discriminating power of the rarity threshold. By contrast, the deep learning method is less affected by these limitations because it detects recurrence-space geometry rather than deviations from a learned attractor baseline.

\begin{figure*}[ht!]
    \centering
    \includegraphics[width=\textwidth]{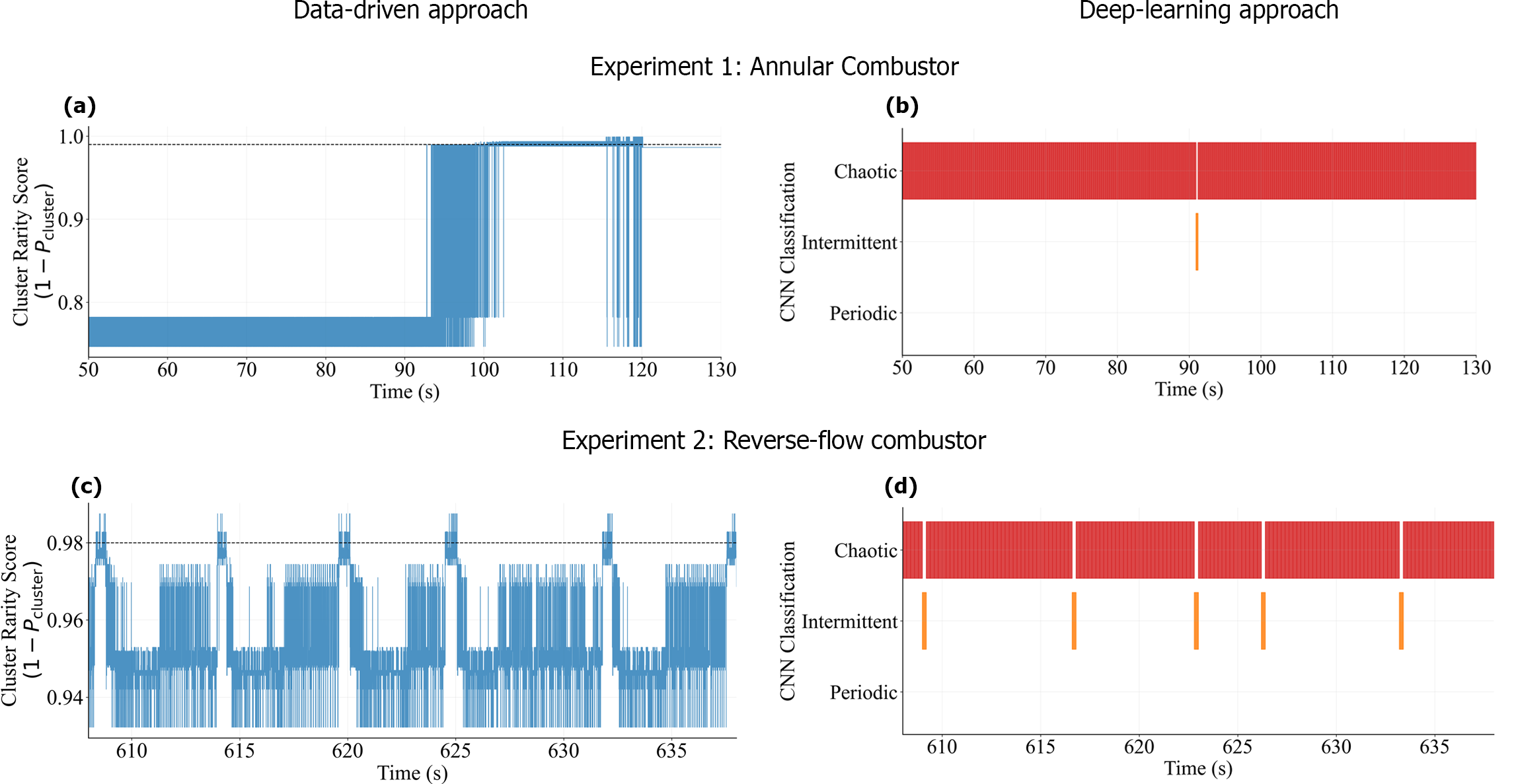}
\caption{\footnotesize  Time-resolved prediction traces. (a,c) Cluster rarity score $(1 - P_{\mathrm{cluster}})$ for Experiment~1 (annular combustor) and Experiment~2 (reverse-flow combustor), respectively; the dashed horizontal line denotes the detection threshold $\theta$. (b,d) CNN classification traces for Experiment~1 and Experiment~2, respectively, with orange segments denoting intermittent classifications and red segments denoting chaotic classifications.}    \label{fig:classification_traces}
\end{figure*}

Time-resolved prediction traces for Experiment~2 are shown in Fig.~\ref{fig:classification_traces}(c,d). The cluster rarity score remains close to the detection threshold throughout the test window, consistent with the diffuse attractor geometry of this configuration. The CNN classification trace shows intermittent detections immediately preceding each of the five recurring instability episodes.

\subsection{Comparative assessment\label{sec:results_comparison}} \addvspace{10pt}

The cluster-based method provides a baseline that shares the phase-space reconstruction step with the deep learning framework but is additionally calibrated on data from the target combustor.  The comparison therefore assesses whether the recurrence-matrix representation, combined with synthetic-only training, can match or exceed a baseline that benefits from configuration-specific calibration.

The zero-shot claim applies to the CNN classifier, which is trained on synthetic data and evaluated zero-shot on experimental signals. The preprocessing stage is used only to extract the slow-time amplitude envelope from the pressure signal. For Experiment~1, the short-time RMS envelope requires no prior knowledge of the instability frequency band. For Experiment~2, a 120--170~Hz bandpass filter is applied before Hilbert-envelope extraction to suppress fast carrier oscillations and isolate the slow-time modulation associated with instability growth. This requires prior spectral characterization and is therefore a limitation of the preprocessing pipeline. However, identifying dominant acoustic-mode frequencies from short pressure measurements is a standard diagnostic step and remains a weaker requirement than combustor-specific experimental training data.

These results are   consistent with a normal-form  interpretation. Near a bifurcation, systems undergoing the same class of transition can exhibit locally equivalent reduced dynamics, independent of   the details of the physical mechanism~\cite{guckenheimer2013nonlinear}. For type~II intermittency, this means that the laminar-phase block structure in the recurrence matrix is a property of the dynamical regime rather than a property specific to combustor geometry or fuel composition, which provides a theoretical rationale for the observed transfer across configurations.

The applicability of the proposed framework depends on the underlying  mechanism of instability onset, namely type~II intermittency as a precursor to TAI. Generalization is therefore expected for configurations in which instability onset proceeds through type~II intermittency, which has been documented across a range of combustor geometries and operating conditions~\cite{nair2015,indlekofer2021}. By contrast, configurations in which instability onset occurs through abrupt finite-amplitude transitions without an extended intermittent precursor regime, or in which pressure fluctuations are dominated by strong broadband stochastic forcing that obscures recurrence structure, may not be reliably detected by the present framework.

\subsection{Comparison with existing methods\label{sec:results_existing}} \addvspace{10pt}

Existing TAI prediction methods~\cite{nair2014b,nair2015,hachijo2019,kobayashi2019,zhou2021,lyu2021,cellier2021} have demonstrated the ability to detect instability precursors using a range of statistical, dynamical-systems, and machine learning approaches. Many of these methods, however, remain system-specific, relying either on threshold calibration or on training datasets collected from the target combustor configuration. More recently, Wang et al.~\cite{wang2024} proposed a recurrence-matrix-based framework using a ResNet-18 architecture for TAI prediction in a sub-scale rocket combustor. In that study, the model was trained directly on experimental data from the target system, with labels defined using a threshold on peak-to-peak pressure amplitude.

The framework proposed here differs from these approaches in several ways. First, the model is trained exclusively on synthetic trajectories generated by a reduced-order dynamical model, allowing deployment on experimental combustor measurements without configuration-specific retraining. Second, the labeling procedure is based on classical nonlinear dynamical-state classification using the 0--1 test and intermittency analysis~\cite{gottwald2004,klimaszewska2009}, avoiding the need for manually selected amplitude thresholds. Third, the training procedure requires only a limited number of labeled recurrence matrices. Together, these properties make the framework particularly suitable for combustion systems where instability data are scarce or expensive to obtain.

\section{Conclusions\label{sec:conclusions}} \addvspace{10pt}

This work investigated two  phase-space-based frameworks for thermoacoustic-instability precursor detection and evaluated them on two experimentally distinct combustor configurations. Across both configurations, the results show that reconstructed phase-space geometry contains   information predictive of the approach to instability.

The cluster-based framework confirms that instability precursors  appear as excursions into rarely visited regions of the reconstructed attractor. However, its reliance on experimentally derived probability distributions limits generalization and requires retraining for new operating conditions or combustor configurations. This limitation is most evident in the reverse-flow combustor, where recurring instability episodes and diffuse attractor geometry weaken the discriminating power of rarity-based detection.

By contrast, the CNN-based recurrence-learning framework achieved longer warning times in both experiments without requiring experimental training data. The results indicate that recurrence matrices encode dynamical signatures of type~II intermittency that remain informative across synthetic reduced-order-model dynamics and experimental combustor measurements. This supports the use of recurrence-matrix representations to detect instability precursors across combustor configurations.

Overall, the findings suggest that synthetic training based on reduced-order dynamical models may provide a practical route toward thermoacoustic-instability forecasting when labeled experimental data are limited. Future work will extend the framework to multivariate sensing, broader combustor configurations, robustness to measurement uncertainty, and integration with closed-loop combustion-control systems.

\acknowledgement{CRediT authorship contribution statement} \addvspace{10pt}

{\bf R. Agarwal:} Conceptualization, Methodology, Software, Formal analysis, Investigation, Visualization, Writing -- original draft. {\bf M.A. Mohamad:} Conceptualization, Methodology, Supervision, Writing -- review \& editing, Funding acquisition.

\acknowledgement{Declaration of competing interest} \addvspace{10pt}

The authors declare that they have no known competing financial interests or personal relationships that could have appeared to influence the work reported in this paper.

\acknowledgement{Acknowledgments} \addvspace{10pt}

The authors acknowledge financial support from Alberta Innovates and the Natural Sciences and Engineering Research Council of Canada (NSERC). The authors also  thank Dr. Sina Kheirkhah for providing the experimental dataset from Heydarlaki et al.~\cite{heydarlaki2019}, and Thomas Indlekofer and the turbulent combustion lab at NTNU for providing the experimental dataset~\cite{indlekofer2021}.

\footnotesize
\baselineskip 9pt

\onecolumn
\small
\baselineskip 10pt
\setlength{\parindent}{0pt}
\setlength{\parskip}{5pt}
\setcounter{section}{0}
\renewcommand{\thesection}{S\arabic{section}}
\renewcommand{\theHsection}{S\arabic{section}}
\setcounter{figure}{0}
\renewcommand{\thefigure}{S\arabic{figure}}
\renewcommand{\theHfigure}{S\arabic{figure}}
\setcounter{table}{0}
\renewcommand{\thetable}{S\arabic{table}}
\renewcommand{\theHtable}{S\arabic{table}}
\setcounter{equation}{0}
\renewcommand{\theequation}{S\arabic{equation}}
\renewcommand{\theHequation}{S\arabic{equation}}
\begin{center}
{\Large\bfseries Supplementary Material\par}
{\large\bfseries Zero-shot prediction of thermoacoustic instability precursors via phase-space reconstruction and CNN-based recurrence learning\par}
Rahul Agarwal and Mustafa A. Mohamad\par
\end{center}
\noindent\rule{\textwidth}{0.5pt}
\section{Reduced-order model parameters and numerical integration details}\addvspace{10pt}
The reduced-order model used to generate the synthetic training data was integrated using the parameter set in Table~\ref{tab:rom_parameters}, adapted from Nair and Sujith~\cite{nair2015}.

\begin{table}[htbp]
\footnotesize
\centering
\renewcommand{\arraystretch}{1.08}
\setlength{\tabcolsep}{5pt}
\caption{Parameters for the reduced-order thermoacoustic model.}
\label{tab:rom_parameters}
\begin{tabular}{lll}
\toprule
Symbol & Description & Value \\
\midrule
$c_0$ & Speed of sound & $700~\mathrm{m/s}$ \\
$\gamma$ & Ratio of specific heats & $1.4$ \\
$L$ & Combustor length & $0.7~\mathrm{m}$ \\
$L_c$ & Flame location & $0.05~\mathrm{m}$ \\
$d$ & Step height & $0.025~\mathrm{m}$ \\
$\xi_1$ & First-mode damping rate & $29~\mathrm{s^{-1}}$ \\
$St$ & Strouhal number & $0.35$ \\
$N_{\mathrm{modes}}$ & Number of acoustic modes & $10$ \\
$\beta$ & Heat-release coefficient & $6 \times 10^{3}$ \\
$\alpha_0$ & Mean convection ratio & $0.2$ \\
$\sigma_\alpha$ & Turbulent convection std. & $0.02$ \\
$\Delta t$ & Integration time step & $5 \times 10^{-5}~\mathrm{s}$ \\
\bottomrule
\end{tabular}
\end{table}

\section{Synthetic dataset generation and labeling}\addvspace{10pt}

Synthetic training data was generated by sweeping the mean flow velocity over 30 equally spaced values in the range $U_0 \in [7.0,\,10.0]$~m/s. For each value of $U_0$, the reduced-order model was integrated for 0.2~s. Each pressure signal was partitioned into overlapping segments (window size 500~samples, 50\% overlap), and time-reversed copies of each segment were appended to augment the dataset.

This process generated 900 recurrence matrices. Following classification, 766 matrices received valid labels and were retained for CNN training: 264 periodic (label~0), 95 intermittent (label~1), and 407 chaotic (label~2). The remaining 134 matrices were discarded as dynamically ambiguous.

\begin{figure}[htbp]
    \centering
    \includegraphics[width=0.75\textwidth]{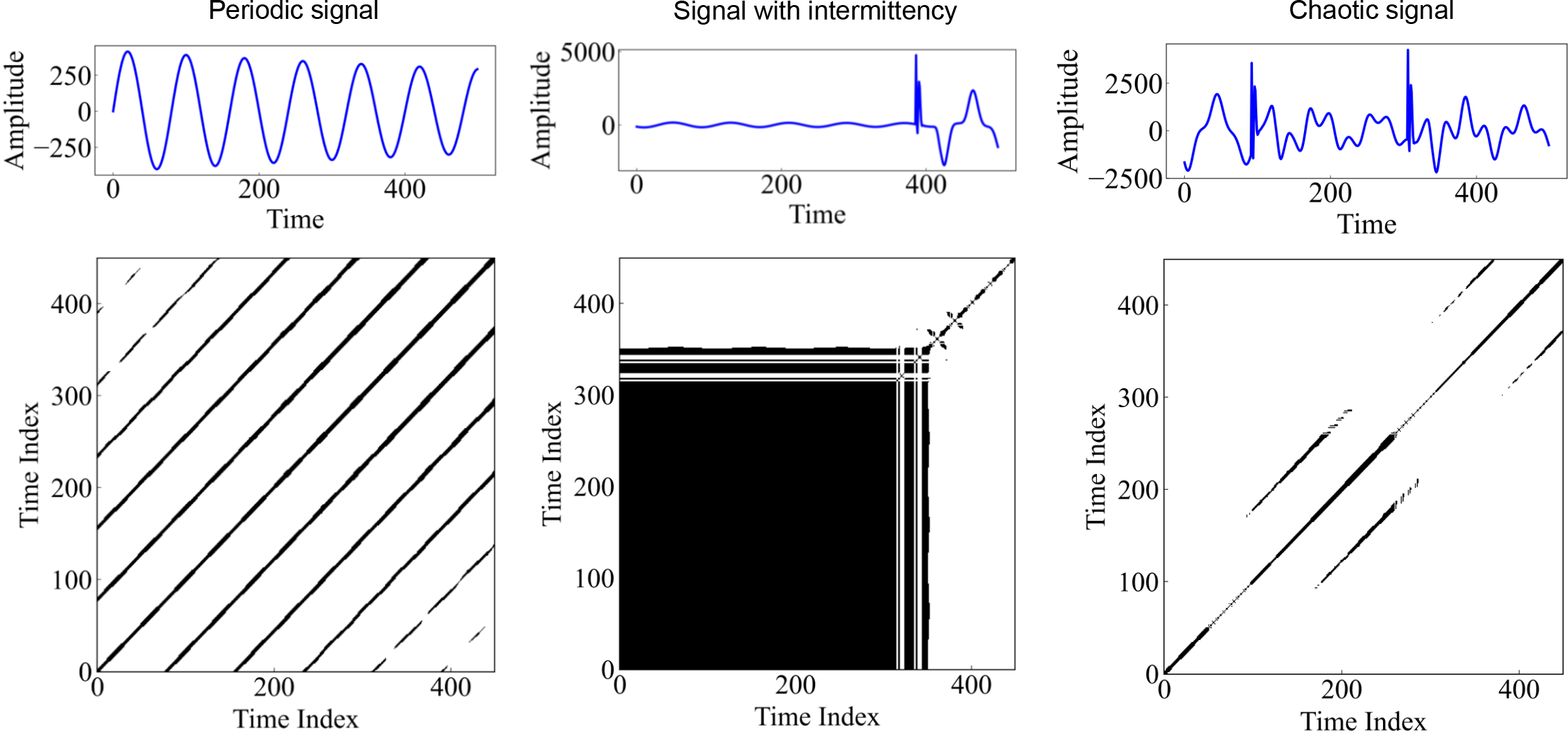}
    \caption{\footnotesize Synthetic pressure signals generated from the reduced-order model and their corresponding recurrence matrices. Each column corresponds to a distinct  regime: periodic (left), intermittent (center), and chaotic (right). Top row: pressure amplitude as a function of time index. Bottom row: binary recurrence matrix computed from the phase-space reconstruction of the corresponding signal.} %
    \label{fig:synthetic_signals}
\end{figure}

Representative synthetic pressure signals at select values of $U_0$ and their corresponding recurrence matrices are shown in Fig.~\ref{fig:synthetic_signals}.

\newpage
\section{CNN training and inference details}\addvspace{10pt}

The network was trained using the Adam optimizer with a learning rate of $1\times10^{-3}$ and a batch size of 16 for 50 epochs using a cross-entropy loss function. The 766 labelled recurrence matrices were partitioned into training and validation sets using an 80/20 random split with a fixed random seed of 42, yielding 612 training samples and 154 validation samples. Prior to training, all recurrence matrices were resized to $450 \times 450$ pixels using linear interpolation before input to the CNN.

\section{Intermittency classification details}\addvspace{10pt}

Intermittency classification follows the recurrence-based framework of Klimaszewska and \.{Z}ebrowski~\cite{klimaszewska2009}. The process identifies the rectangular laminar-phase structures characteristic of type~II intermittency in binary recurrence matrices.

Given a recurrence matrix $R_{ij}$, the largest connected component $\mathcal{C}$ of recurrent points is identified using a flood-fill algorithm under 4-connectivity. The parameter $F_a = |\mathcal{C}|$ denotes the number of recurrent points contained in the connected component.

The bounding box of $\mathcal{C}$ is determined from its row and column extents,
$
(i_{\min}, i_{\max}), \, (j_{\min}, j_{\max}),
$
and the filling ratio is defined as
\begin{equation}
F_b =
\frac{F_a}
{(i_{\max}-i_{\min}+1)(j_{\max}-j_{\min}+1)}.
\end{equation}

By construction, $F_b = 1$ when the connected component completely fills its bounding rectangle, corresponding to the uniformly recurrent block structures associated with laminar intermittent phases. Segments satisfying
\begin{equation}
|F_b - 1| < 0.1
\end{equation}
are classified as intermittent (label~1).

If the intermittency criterion is not satisfied, the 0--1 chaos test is subsequently applied for classification of periodic and chaotic dynamics:
\[
K \le 0.2 \rightarrow \text{periodic (label~0)},
\]
\[
K \ge 0.8 \rightarrow \text{chaotic (label~2)}.
\]
Segments with $0.2 < K < 0.8$
are discarded as  ambiguous.
\end{document}